# Integer ratios in the global mean energy flow system of Earth

Miklos Zagoni[1]

[1]Eotvos Lorand University, Faculty of Natural Sciences, Budapest, Hungary (retired)

**Abstract** Scrutinizing published estimates of Earth global energy budget, integer ratios may be identified among the flux components of the annual global mean energy flow system. The longwave cloud radiative effect (LWCRE) at the top of the atmosphere (TOA) is defined as the difference of clear-sky and all-sky outgoing longwave radiation (OLR). Similarly, LWCRE at the surface is given as the difference between all-sky and clear-sky downward longwave radiation (DLR) from the atmosphere to the surface. Their magnitudes are close to each other: some studies report exactly the same value; others report a only negligible difference; in certain studies, the value at the TOA is higher, in others the reverse is true. This quantity not only connects clear-sky and all-sky radiative energy flows but also appears to act as the pacemaker of the entire global mean energy flow system. As we will show, each of its energy-flow components, clear-sky and all-sky, shortwave (SW) and longwave (LW), at the TOA, within the atmosphere and at the surface, can be expressed as integer multiples of a unit flux with a numerical value very close to LWCRE, and with differences much smaller than the acknowledged observational uncertainty. Here we show these integer ratios in energy budget estimates from multiple sources: the NASA CERES satellite-based datasets (spanning multiple decades of observations); the data from 30 years of the GEWEX project (Stephens et al. 2023); and climate model computations as presented in the IPCC assessments. Given the nature of the subject and the early stage of this research, our observations are presented primarily through numerical tables and graphical illustrations, with only brief verbal explanations; a deeper understanding of this behavior of the fluxes requires further investigations.

**Keywords**: Earth energy balance, global mean energy flow components, integer ratio systems

## 1 Introduction

Surveys in Geophysics published a special collection of workshop presentations under the title “Observing and Modeling Earth’s Energy Flows”. The concluding paper of the issue is a study with the same title (Stevens and Schwartz 2012). Scrutinizing the energy balance diagram (Fig. 1), using LWCRE from the same study as 26.5 $Wm^{-2}$, we realized that most of the flux components (also given in their Table 1) are integer multiples of LWCRE within the noted uncertainty ranges of $2\sigma$. The TOA fluxes are integer multiples of the unit flux when expressed over Earth's cross-sectional disk intercepting solar radiation (i.e., before division by 4 for spherical weighting); and the remaining fluxes are very close to integer multiples; see our Table 1 and Figure 1.

| *Flux* | SS12 | **N** | **N** × 26.5 ($Wm^{-2}$) | Difference |
| --- | --- | --- | --- | --- |
| Incident SW TOA | 340 | **51**/4 | 338 | –2 |
| Reflected SW TOA | 100 | **15**/4 | 99.4 | –0.6 |
| Outgoing LW TOA | 239 | **36**/4 | 238.5 | –0.5 |
| Absorbed SW Surface | 162 | **6** | 159 | –3 |
| Downward LW Surface | 342 | **13** | 344.5 | +2.5 |
| Upward LW Surface | 397 | **15** | 397.5 | +0.5 |
| Latent + Sensible heat flux | 106 | **4** | 106 | 0 |

***Table 1**. Estimates of components of the global mean energy flow system by Stevens and Schwartz (2012) (SS12); the N (integer) numbers; flux value from the integer positions; and their difference from SS12.*

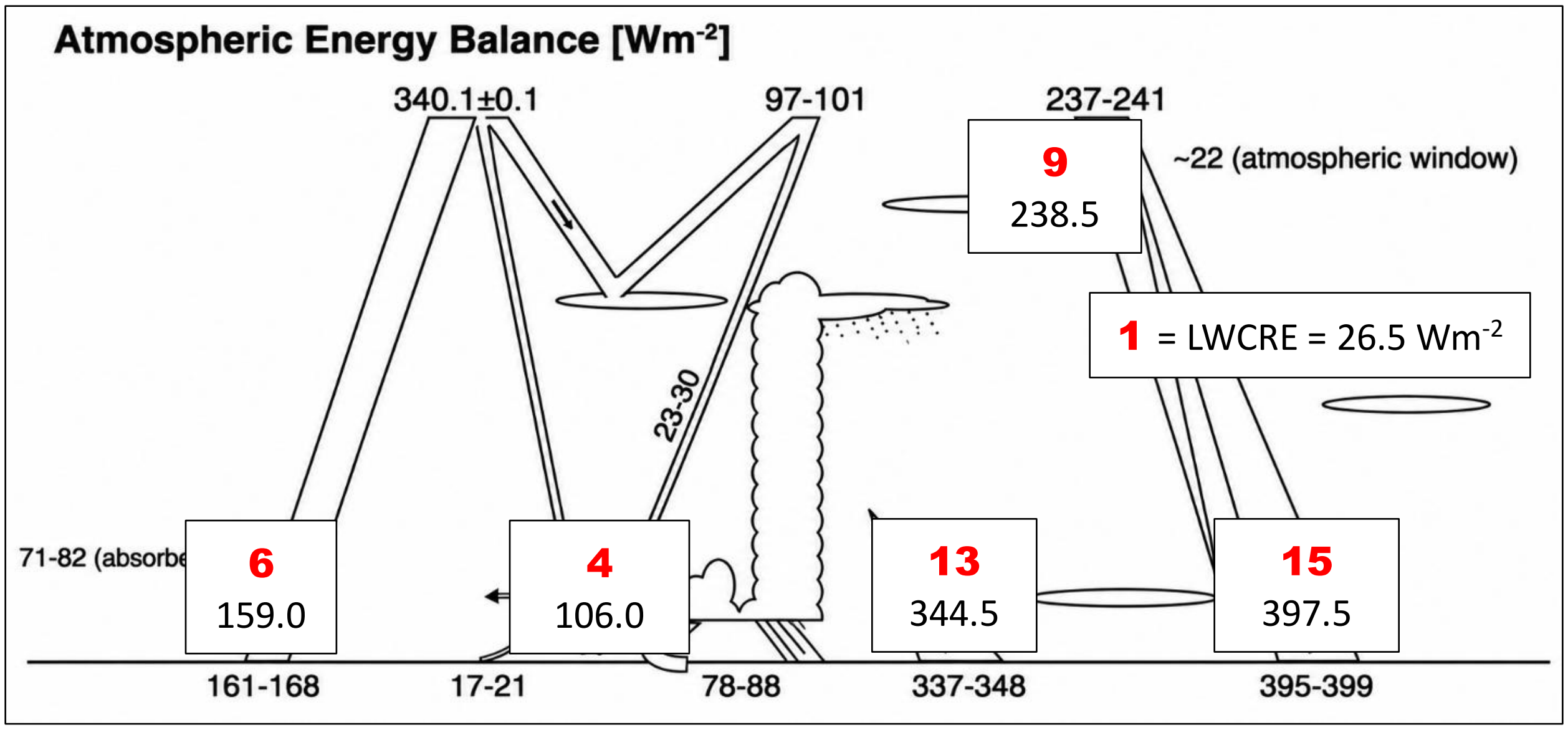

***Figure 1*** *Atmospheric energy balance diagram modified from Stevens and Schwartz (2012). Longwave cloud radiative effect (LWCRE) is taken from that study as 26.5 $Wm^{-2}$; its integer multiples (shown in red bold typeface) and their corresponding flux values (in $Wm^{-2}$) in text boxes are our additions.*

Such an integer ratio system is counterintuitive in the accepted climate theory, so, before taking these data seriously, we awaited further confirmation.

Fortunately, in the same year, another update on Earth’s energy balance was published in light of the latest global observations (Stephens et al. 2012), with the advantage of presenting both all-sky and clear-sky values in the longwave part of the system, and including LWCRE in the diagram of Figure B1; see Table 2, and Figure 2.

| *Top of atmosphere* | Stephens et al. (2012) | Uncertainty ± | **N** | **N** × 26.7 ($Wm^{-2}$) (TOA)<br>**N** × 26.6 ($Wm^{-2}$) (SFC) | Diff |
|---|---|---|---|---|---|
| TOA imbalance | 0.6 | 0.4 | | | |
| Incident SW | 340.2 | 0.1 | **51**/4 | 340.4 | 0.2 |
| Reflected SW | 100.0 | 2 | **15**/4 | 100.1 | 0.1 |
| Outgoing LW (all-sky) | 239.7 | 3.3 | **36**/4 | 240.3 | 0.6 |
| Outgoing LW (clear-sky) | 266.4 | 3.3 | **40**/4 | 267.0 | 0.6 |
| LWCRE at TOA | 26.7 | 4 | **1** | 26.7 | 0 |
| *Surface* | | | | | |
| Absorbed SW | 165 | 6 | **6** | 160.2 | –4.8 |
| Downward LW (all-sky) | 345.6 | 9 | **13** | 345.8 | 0.2 |
| Downward LW (clear-sky) | 319 | 9 | **12** | 319.2 | 0.2 |
| LWCRE at SFC | 26.6 | 5 | **1** | 26.6 | 0 |
| Upward LW | 398 | 5 | **15** | 399.0 | +1.0 |
| Latent + Sensible heat flux | 112 | 10 | **4** | 106.4 | –5.6 |

***Table 2**. Global mean TOA and surface, clear-sky and all-sky flux values by Stephens et al. (2012), integer positions, and their differences.*

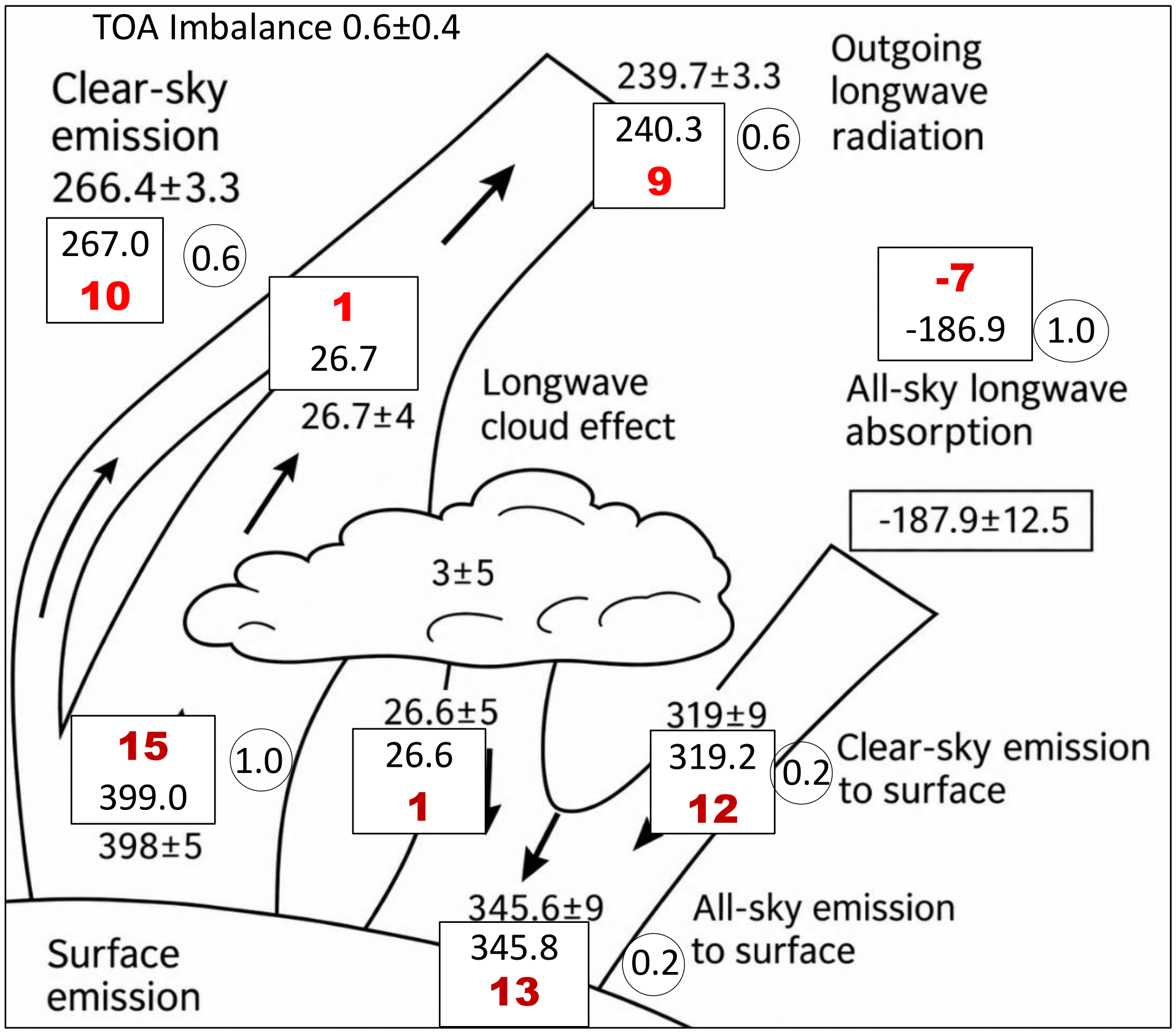

***Figure 2.*** *Modified from the longwave part of Figure B1 from Stephens et al. (2012), black textboxes, including integer positions (unit one is LWCRE at TOA = 26.7 $Wm^{-2}$ in red, LWCRE at surface = 26.6 $Wm^{-2}$ in darker red). Numbers in black circles are differences between the original values and the integer multiples (our additions)*

We now focus on outgoing longwave radiation. We assign integer positions to these fluxes from 1 unit = LWCRE at TOA = 26.7 $Wm^{-2}$ as 10 units = 267.0 $Wm^{-2}$ for clear-sky, and as 9 units = 240.3 $Wm^{-2}$ for all-sky; then apply a reduction in OLR by the reported TOA imbalance of 0.6 $Wm^{-2}$, and the resulting 239.7 $Wm^{-2}$ and 266.4 $Wm^{-2}$ are the values reported in the study. At the surface, LWCRE = 26.6 ±5 $Wm^{-2}$, practically the same as the TOA value; using this, Downward LW all-sky = 13 units = 345.8 $Wm^{-2}$, while the published value is less only by 0.2 $Wm^{-2}$; and the same difference appears in the clear-sky component; negligible, compared to the noted ±9 $Wm^{-2}$ uncertainty ranges. Although this procedure is not mentioned in the paper, the close agreement of these flux values warrants further investigation. Integer position for Surface emission is 15 units = 399 $Wm^{-2}$, while the diagram presents 398 ± 5 $Wm^{-2}$. These values imply an atmospheric longwave cooling of –7 units = –186.9 $Wm^{-2}$; the distribution shows –187.9 $Wm^{-2}$; 1 $Wm^{-2}$ difference, compared to the acknowledged ±12.5 $Wm^{-2}$.

This study seems to establish the integer positions for OLR(clear-sky), OLR(all-sky), DLR (clear-sky), DLR (all-sky) and ULW as 10, 9, 12, 13 and 15 units, with 1 unit = LWCRE = 26.7 $Wm^{-2}$. The following year saw the publication of IPCC AR5 (2013), which provided us with a global mean radiation budget, based on Wild et al. (2013) data.

## 2 Data

| *Top of atmosphere* | IPCC (2013) | Uncertainty range | **N** | **N** × 26.67 ($Wm^{-2}$) | Difference |
|---|---|---|---|---|---|
| Incoming solar | 340 | (340, 341) | **51**/4 | 340.04 | 0.04 |
| Solar reflected | 100 | (96, 100) | **15**/4 | 100.01 | 0.01 |
| Thermal outgoing | 239 | (236, 242) | **36**/4 | 240.03 | 1.03 |
| *Atmosphere* | | | | | |
| Solar absorbed | 79 | (74, 91) | **3** | 80.01 | 1.01 |
| *Surface* | | | | | |
| Solar down | 185 | (179, 189) | **7** | 186.69 | 1.69 |
| Solar reflected | 24 | (22, 26) | **1** | 26.67 | 2.67 |
| Solar absorbed | 161 | (154, 166) | **6** | 160.02 | –0.98 |
| Thermal down | 342 | (338, 348) | **13** | 346.71 | 4.71 |
| Thermal up | 398 | (394, 400) | **15** | 400.05 | 2.05 |
| Evaporation + Sensible | 104 | (90, 109) | **4** | 106.68 | 2.68 |

***Table 3**. Global mean TOA, in-atmosphere and surface, solar, thermal and nonradiative fluxes from IPCC AR5 (2013) WGI Figure 2.11. Here we use a refined estimate for the unit flux as 26.67 $Wm^{-2}$ which seems to establish better agreement.*

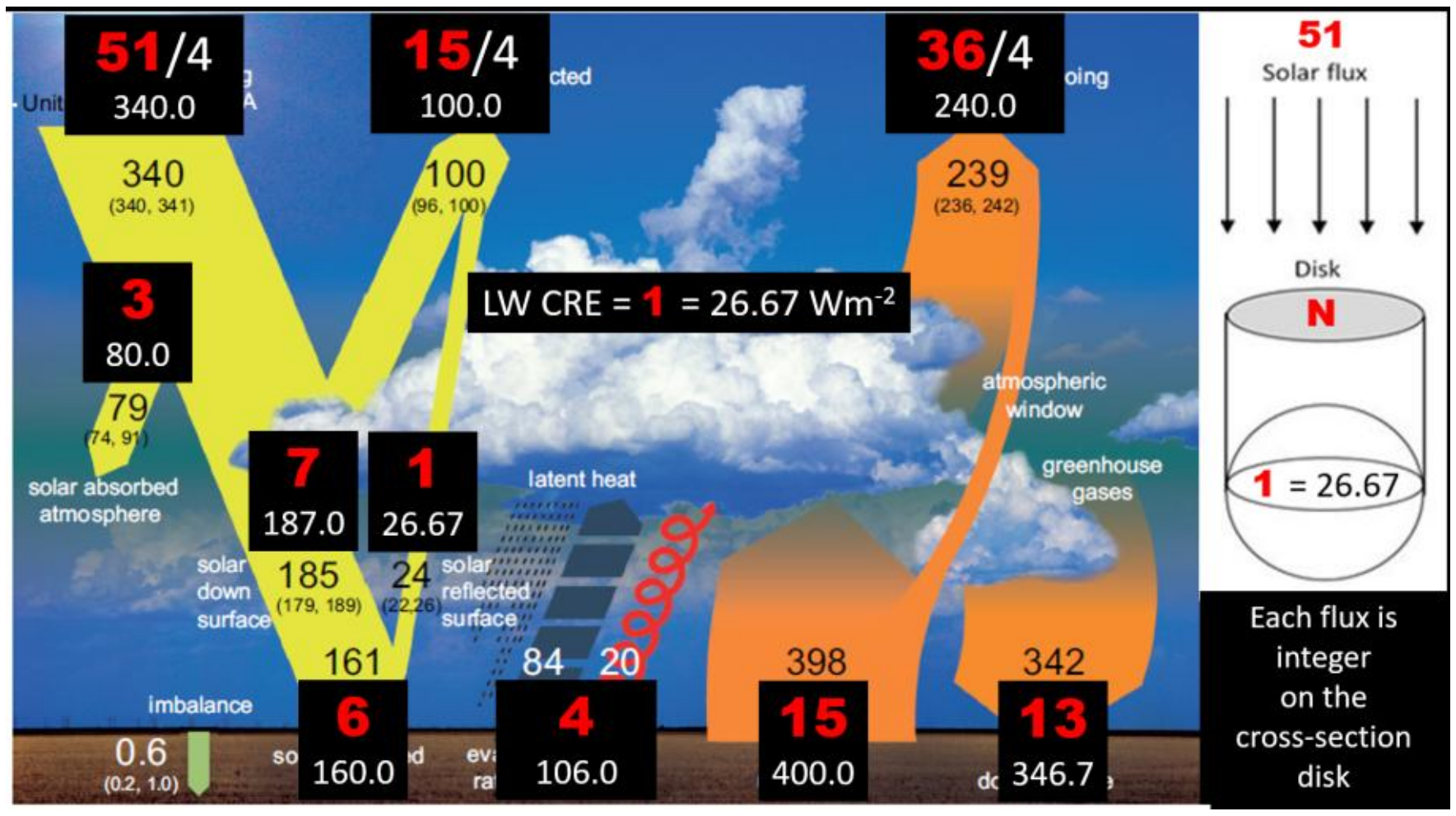

***Figure 3.** The IPCC AR5 (2013) global energy balance (Fig. 2.11), with our black textboxes, including integer positions (unit one is a refined LWCRE = 26.67 $Wm^{-2}$ in red).*

The fluxes are close to their respective integer positions, typically within their reported uncertainty ranges, with a few exceptions, such as reflected solar radiation and upward thermal radiation at the surface, for which the deviations beyond the reported uncertainty ranges are still less than 1 $Wm^{-2}$. Notice that the normalized greenhouse factor,

$$g = \frac{ULW - OLR}{ULW}$$

[reads as g = G/(Upward LW at the surface) = [(Upward LW at the surface) – (Outgoing LW radiation)] / (Upward LW at the surface)], expressed in integer positions for all-sky data is g(all-sky) = (15 – 9)/15 = 0.4; while the flux values from the diagram give g(all-sky) = (398 – 239)/398 = 0.3995.

Here an important observation can be made. If incoming solar at TOA = 51/4, reflected solar = 15/4 and outgoing thermal is 36/4 units, it can be inferred that on the intercepting cross-section disk to incoming solar radiation (that is, before division by 4 for spherical weighting), the flux values are integers, and are related to total solar irradiance of TSI = 51 units.

In the subsequent year, CERES data appeared in a global energy budget diagram (Loeb 2014), see Table 4 and Figure 4.

| *Top of atmosphere* | Loeb (2014) | Uncertainty range | **N** | **N** × 26.67 ($Wm^{-2}$) | Difference |
|---|---|---|---|---|---|
| Incoming Solar Radiation | 340 | (339.9, 340.1) | **51**/4 | 340.0 | 0.0 |
| Reflected Solar Radiation | 100 | (99, 101) | **15**/4 | 100.0 | 0.0 |
| Outgoing LW Radiation | 240 | (238, 242) | **36**/4 | 240.0 | 0.0 |
| *Atmosphere* | | | | | |
| Absorbed by Atmosphere | 78 | (73, 83) | **3** | 80.0 | 2.0 |
| Atmosphere LW Cooling | -187 | (-179, -195) | **-7** | -186.7 | 0.3 |
| *Surface* | | | | | |
| Solar down | 186 | (181, 191) | **7** | 186.7 | 0.7 |
| Reflected at Surface | 24 | (17, 31) | **1** | 26.67 | 2.67 |
| SW Absorbed at Surface | 162 | (154, 166) | **6** | 160.02 | –1.98 |
| LW Absorbed at Surface | 345 | (338, 352) | **13** | 346.71 | 1.71 |
| Thermal up | 398 | (395, 400) | **15** | 400.05 | 2.05 |
| Sensible heat | 24 | (17, 31) | **1** | 26.67 | 2.67 |
| Latent heat | 78 | (74, 85) | **3** | 80.0 | 2.0 |

***Table 4.*** *Earth’s energy budget from CERES data by Loeb (2014), see also Fig. 4. The unit flux is LWCRE = 26.67 $Wm^{-2}$. Using one decimal place, at TOA the differences are zero; each of the fluxes is essentially within their noted range; the largest difference is less than 2.7 $Wm^{-2}$.*

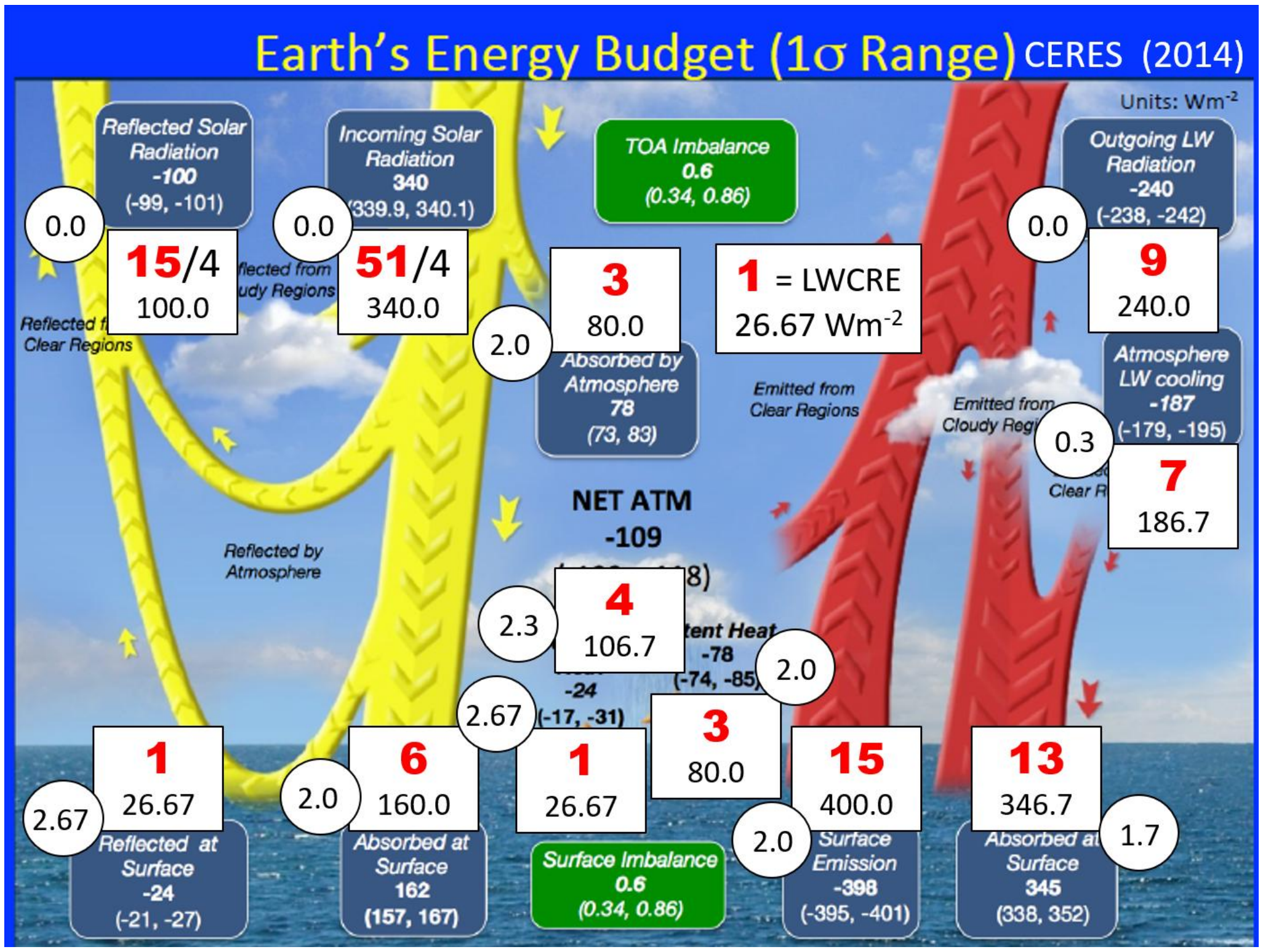

***Figure 4.** Earth’s energy budget based on CERES observations (Loeb 2014), with our black textboxes, including integer positions (the unit is LWCRE = 26.67 $Wm^{-2}$ in red) and the differences in black circles ($Wm^{-2}$). At TOA the differences are zero; in the whole distribution the deviations from the integer positions are essentially within the noted uncertainty ranges; the largest difference 2.67 $Wm^{-2}$. Notice that the sensible and latent heat fluxes occupy separate integer positions.*

Then a coupled energy and water cycle study provided the first accurate estimate of the components of the convective flux (sensible heat, SH and latent heat, LH, i.e., evaporation) separately (Stephens and L’Ecuyer 2015), presenting SH = 25 ± 4 $Wm^{-2}$ and LH = 81 ± 4 $Wm^{-2}$. This can be compared to 1 unit = 26.67 $Wm^{-2}$ and 3 units = 80.01 $Wm^{-2}$, together their convective flux is 106 $Wm^{-2}$, which is 4 units = 106.68 $Wm^{-2}$; the individual differences are 1.67 and –0.99 $Wm^{-2}$, resulting in a net deviation of 0.68 $Wm^{-2}$ in convection.

These works provided only all-sky values. Clear-sky estimates were published by Wild et al. (2018); then Wild (2020) gave a comprehensive comparison of four different data sources, see Figure 5. Here we only recall that the value of “solar reflected TOA” is reported as 53 $Wm^{-2}$ in each of the data sources; and “solar absorbed atmosphere” equals 73 $Wm^{-2}$ in three of the sources, and 70 $Wm^{-2}$ in one data source. IPCC AR6 (2021) reports 53 (52, 55) $Wm^{-2}$ and 73 (67, 78) $Wm^{-2}$, respectively, with 340 $Wm^{-2}$ incoming solar and 267 (265, 270) $Wm^{-2}$ thermal outgoing radiation. These quantities suggest a 340 – 53 – 267 = 20 $Wm^{-2}$ clear-sky TOA imbalance. Interestingly, 2 units correspond to 53.34 $Wm^{-2}$. Thus, the reflected solar flux at the TOA occupies an integer position of 2 units, so Incoming solar = 51/4 units, outgoing thermal = 40/4 units, reflected solar = 8/4 units, yielding a clear-sky TOA imbalance of 3/4 units = 20.01 $Wm^{-2}$, in exact agreement with the reported value.

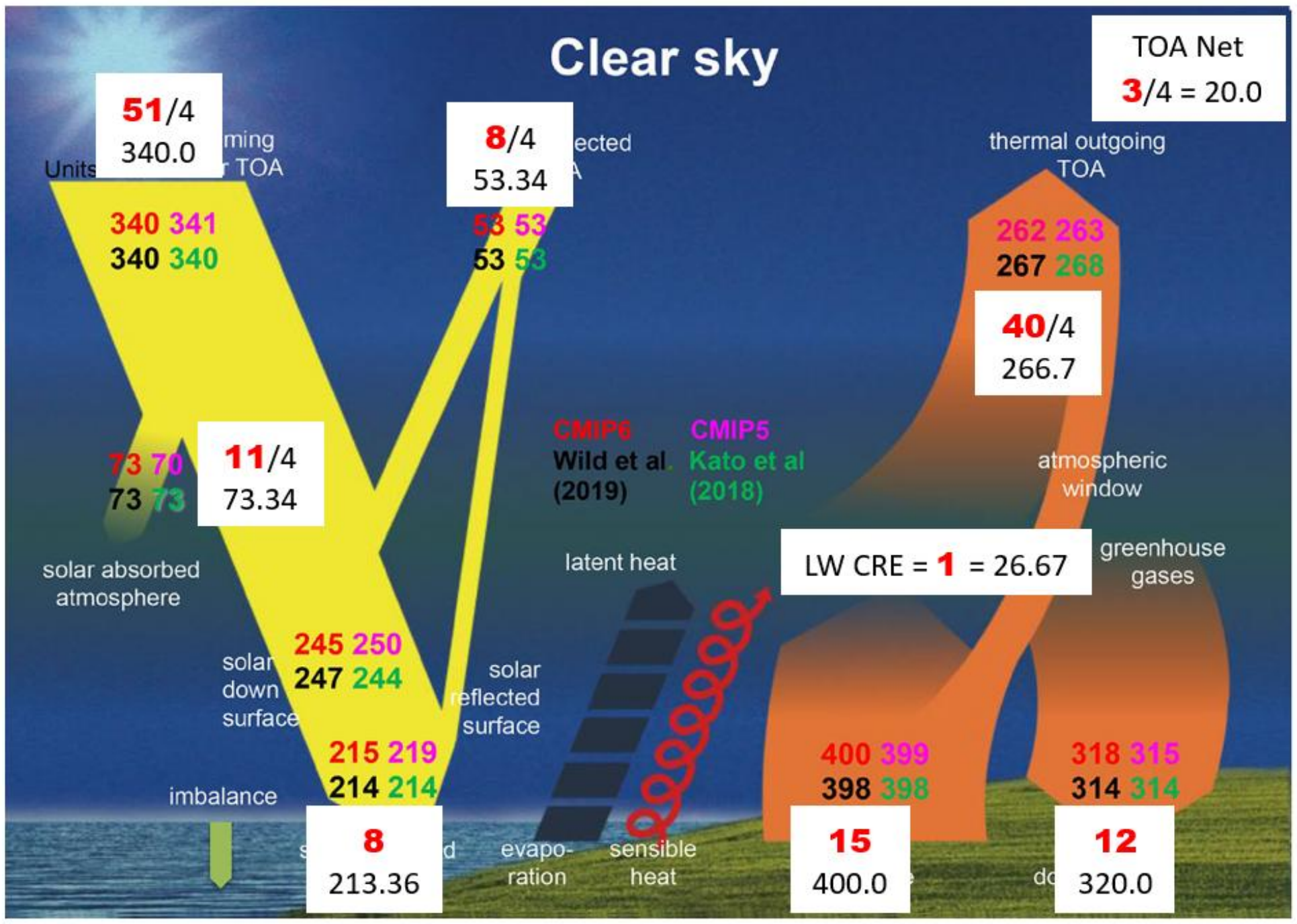

***Figure 5.** Clear-sky estimates from four different data sources by Wild (2020). Notice the accuracy of the integer positions at TOA, including solar reflection and TOA Net imbalance, and the accurate fit of solar absorbed atmosphere. LWCRE as 1 unit is being fit to the position of TSI at 51 units (incoming solar = 51/4 units with 340 $Wm^{-2}$).*

It is obvious that if reflected solar radiation at the TOA, both in clear-sky and all-sky, in the global mean, occupy prescribed integer positions without references to any surface or atmospheric reflectivity and depend solely on total solar irradiance, this would point beyond our current understanding of the processes that define the albedo.

Notice that the all-sky TOA fluxes, including the albedo, were accurately estimated even three decades ago (Wielicki et al. (1995); see Figure 6.

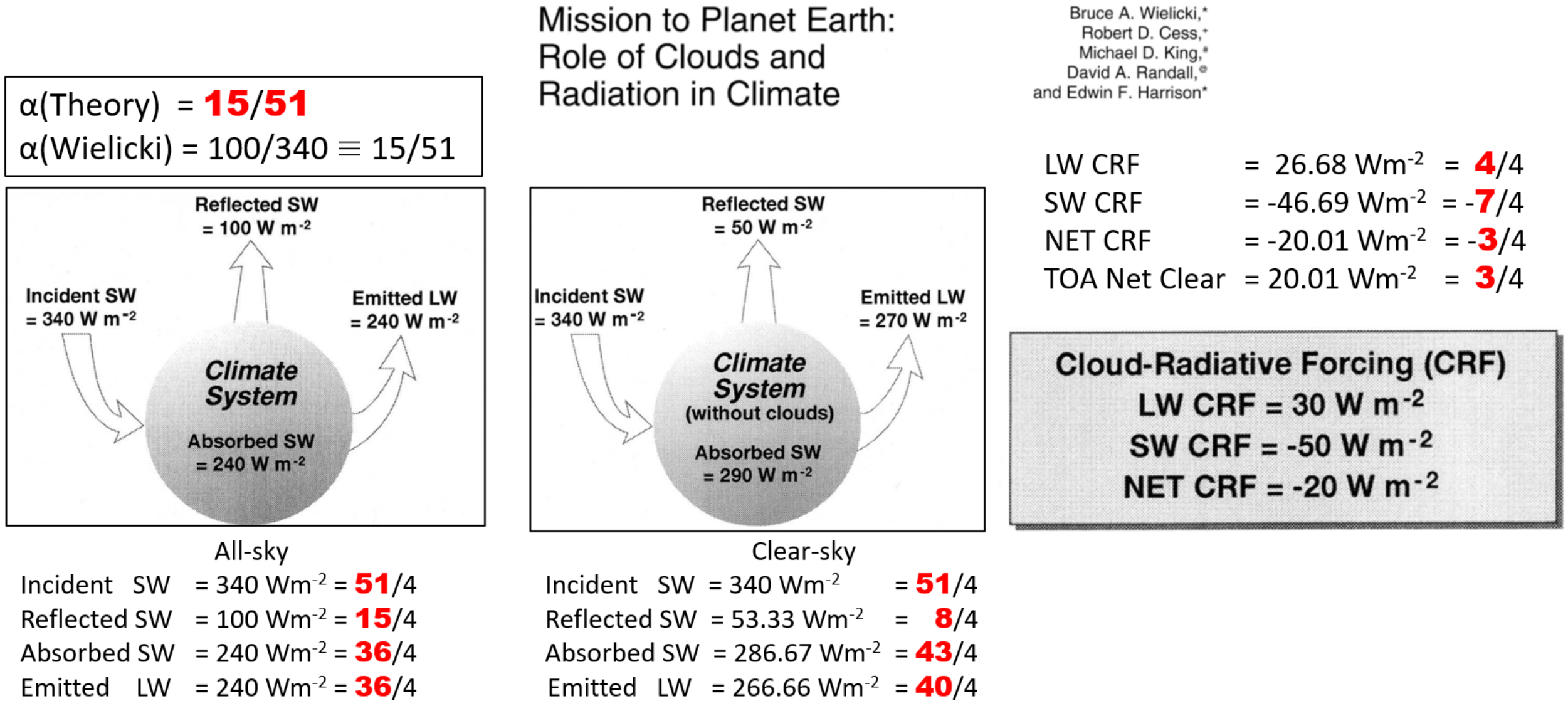

***Figure 6**. After Wielicki et al (1995). Their Figures 1 and 2 provided all-sky and clear-sky estimates. The all-sky data are very close to the most recent observations and equivalent to the integer structure; as well as Net CRF in the clear-sky.*

The most recent CERES data, together with the integer structure, are given in Table 5 (TOA) and Table 6 (Surface).

| **TOA** | **N** | **N** × Unit | EBAF Ed4.2.1<br>Aug 2000 – July 2026 | Difference |
| --- | --- | --- | --- | --- |
| Solar | **51**/4 | **340.22** | **340.22** | **0.00** |
| SW up all | **15**/4 | 100.06 | 98.82 | **-1.24** |
| LW up all | **36**/4 | 240.15 | 240.49 | **0.34** |
| Net all | **0** | 0 | 0.92 | **0.92** |
| SW up clear | **8**/4 | 53.37 | 53.73 | **0.36** |
| LW up clear | **40**/4 | 266.84 | 266.00 | **-0.84** |
| Net clear | **3**/4 | 20.01 | 20.49 | **0.48** |
| SW CRE | **–7**/4 | -46.70 | -45.11 | **1.59** |
| LW CRE | **4**/4 | 26.684 | 25.52 | **-1.16** |
| Net CRE | **–3**/4 | -20.01 | -19.58 | **0.43** |

***Table 5.** CERES EBAF Ed4.2.1 TOA data (26 years from August 2000 through July 2026)*

| **Surface** | **N** | **N** × Unit | EBAF Ed4.2.1<br>Aug 2000 – July 2026 | Difference ($Wm^{-2}$) |
| --- | --- | --- | --- | --- |
| Solar | **51**/4 | **340.22** | **340.22** | **0.00** |
| SW net all | **6** | 160.10 | 163.73 | **3.63** |
| LW down all | **13** | 346.84 | 346.62 | **-0.22** |
| LW up all | **15** | 400.20 | 398.88 | **-1.32** |
| LW net all | **-2** | -53.37 | -52.26 | **1.11** |
| SW net clear | **8** | 213.46 | 211.32 | **-2.14** |
| LW down clear | **12** | 320.20 | 318.44 | **-1.76** |
| LW up clear | **15** | 400.25 | 399.07 | **-1.18** |
| LW net clear | **-3** | -80.05 | -80.63 | **-0.58** |

***Table 6.*** *CERES EBAF Ed4.2.1 Surface data (26 years from August 2000 through July 2026)*

The accurate agreement with the observations calls for further investigation, although an acceptable physical basis is not in the scope of the present study.

Altogether, these findings established a global and annual mean energy flow system in clear-sky and all-sky, for shortwave, longwave, and even non-radiative fluxes, at TOA, within the atmosphere and the surface, that required theoretical explanation. In a companion paper (Zagoni 2026), we presented the basic equations for the core fluxes; here we show that their solution provides the needed integer ratios of these flux components. In Section 3 we show this solution, and in Section 4 we provide a geometric deduction, which aims at deducing even the flux components outside the core solution, in relation to total solar irradiance (TSI) as the sole numerical input parameter.

## 3 Deriving the integer solution: a geometric approach

In Zagoni (2026) it was observed that in clear-sky, the core greenhouse fluxes: the greenhouse effect, outgoing longwave radiation (OLR), upward LW (ULW) at the surface, and the total absorbed radiation ($R_T$) at the surface obey the following integer ratios, as a direct consequence of the two clear-sky equations:

$$G : OLR : ULW : R_T = 1 : 2 : 3 : 4.$$

The simplest geometric representation of this structure starts with Eq. (2) of Zagoni (2026), which may be recognized, for example, in Hartmann (1994, Fig. 2.3):

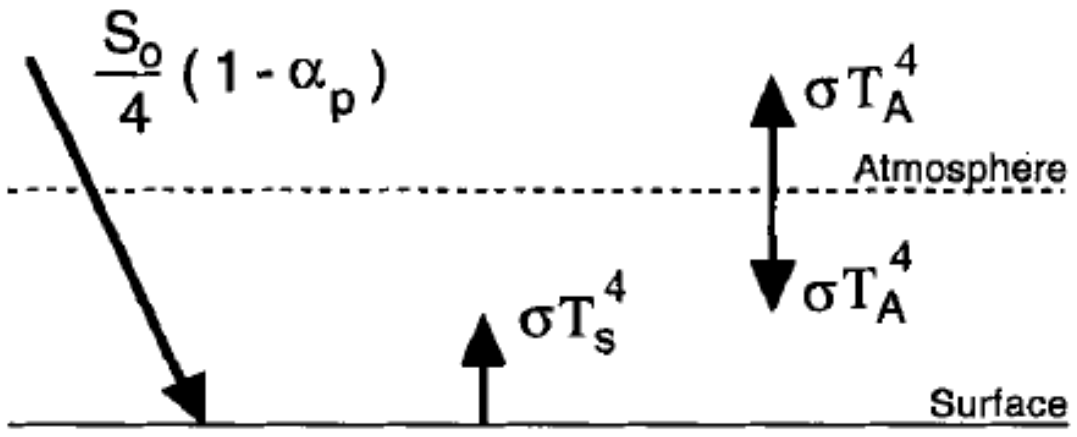

***Figure 7*** *The simplest greenhouse model, after Hartmann (1994, Fig. 2.3).*

Here $\sigma T_s^4 = 2\sigma T_A^4$ . This is the physical content of our Eq. (2): $R_T$ (the total energy absorbed by the surface) equals twice the OLR (although in Eq. (2) surface solar and longwave absorption is not specified). Then introduce convection from Eq. (1) by surface net radiation = OLR/2; hence surface upward LW will be (3/2) OLR. Let us represent these relationships graphically, as shown in Figure 8:

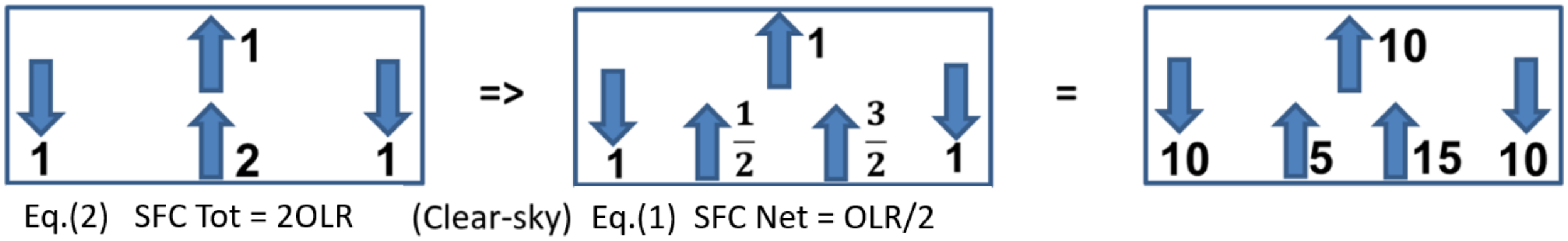

***Figure 8*** *A simple geometric representation of Eq. (2) (left) and Eq. (1) (middle). As the unit is not specified yet, it is multiplied by ten (right).*

We can now choose a unit. Let us recall that the outgoing LW radiation (OLR) at TOA was 10 units in all the above distributions, with LWCRE = 1 unit. Thus, in the right panel we multiplied it by 10. This defines an all-sky system with OLR = 9 units. Further, we had upward LW (ULW) = 15 units in the integer structures. Then, let us remember that downward LW in all-sky and clear-sky was 13 units and 12 units. So, keeping the core ratios for OLR and ULW, we may create the following distribution:

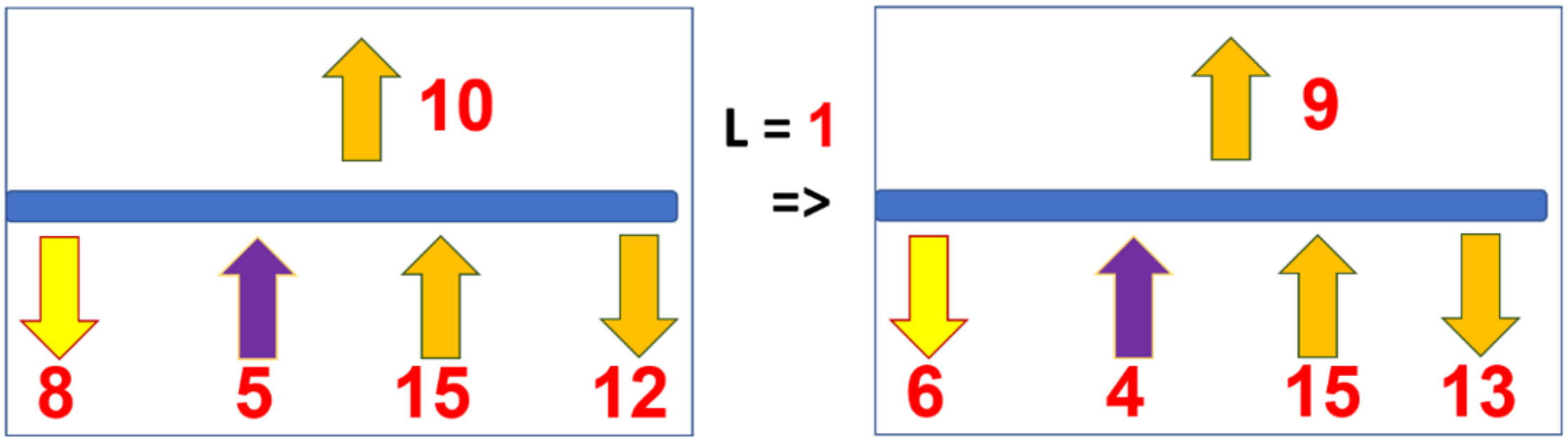

***Figure 9*** *Geometric representation of clear-sky (left) and all-sky (right) structures, with L = LWCRE = 1 unit (shown in red bold typeface).*

In these integer numbers, the four equations take the following form:

Eq. (1) (clear-sky) Surface Net = OLR/2 $\qquad 8 + 12 - 15 = 10/2$

Eq. (2) (clear-sky) Surface Total = 2OLR $\qquad 8 + 12 = 5 + 15 = 2 \times 10$

Eq. (3) (all-sky) Surface Net = (OLR – LWCRE)/2 $\qquad 6 + 13 - 15 = (9 - 1)/2$

Eq. (4) (all-sky) Surface Total = 2OLR + LWCRE $\qquad 6 + 13 = 4 + 15 = 2 \times 9 + 1.$

This is an integer solution of the four equations. No TOA SW fluxes are included. To have a complete set of the flux components, we perform a more detailed geometric investigation, starting from the same simplest geometric model.

# 4 Deduction of the full global mean energy flow system

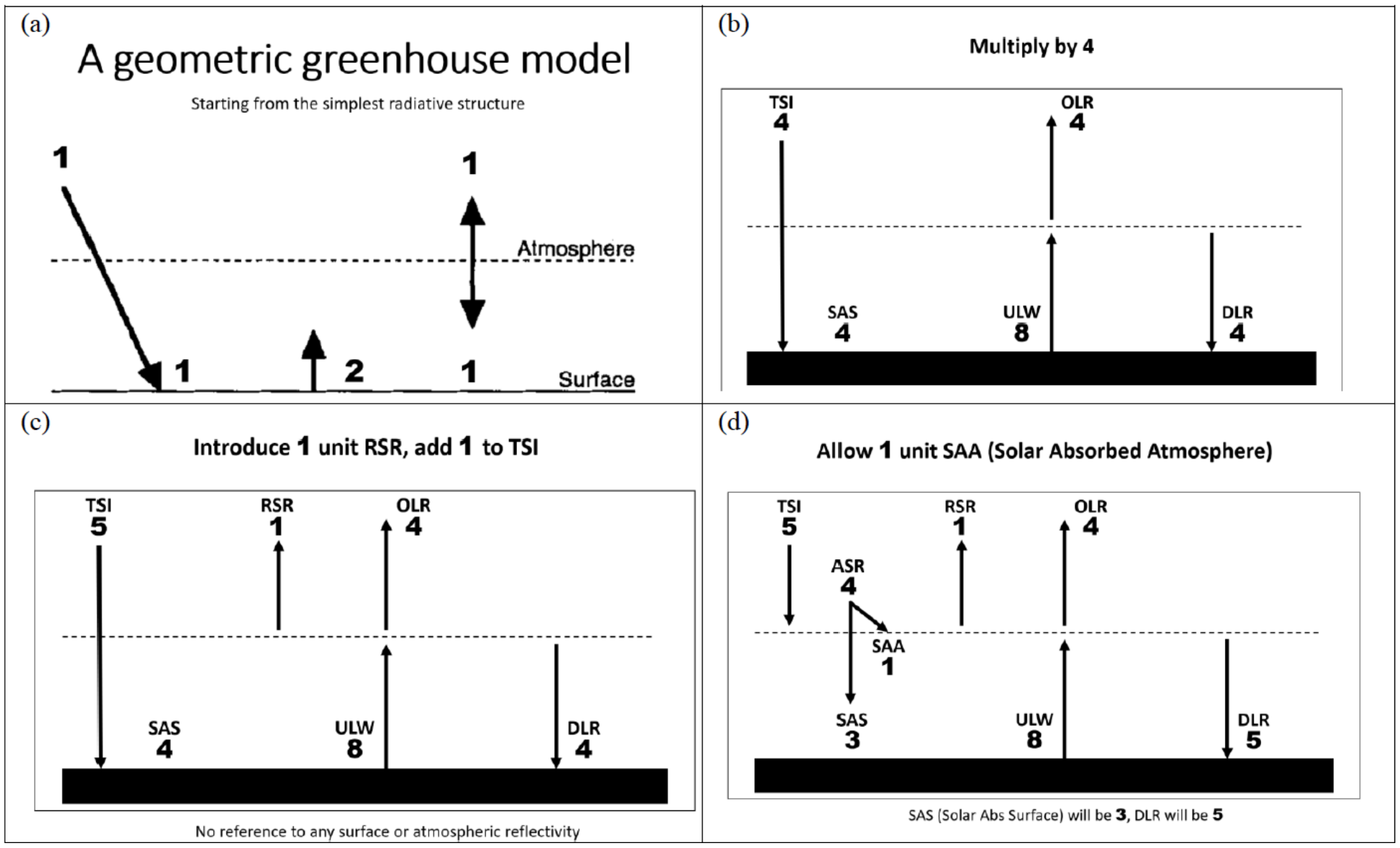

***Figure 10 (a-d)*** *Deduction of the global mean energy flow system. Starting point: Upper row, panel (a) the simplest 1 : 2 : 1 model, representing the core fluxes in Eq. (2). Panel (b): Multiply the unit by four. No other changes are made. Lower row, left panel: The crucial step, introducing 1 unit for Reflected Solar Radiation (RSR) at the top of the atmosphere, without any reference to surface or atmospheric reflective properties. TSI therefore was increased by 1 unit. Lower row, right panel (d) Allow 1 unit for Solar Absorbed by Atmosphere (SAA); this way, Solar Absorbed by Surface (SAS) will decrease to 3 units and, to keep the balance at the surface, Downward Longwave Radiation (DLR) will be increased to 5 units.*

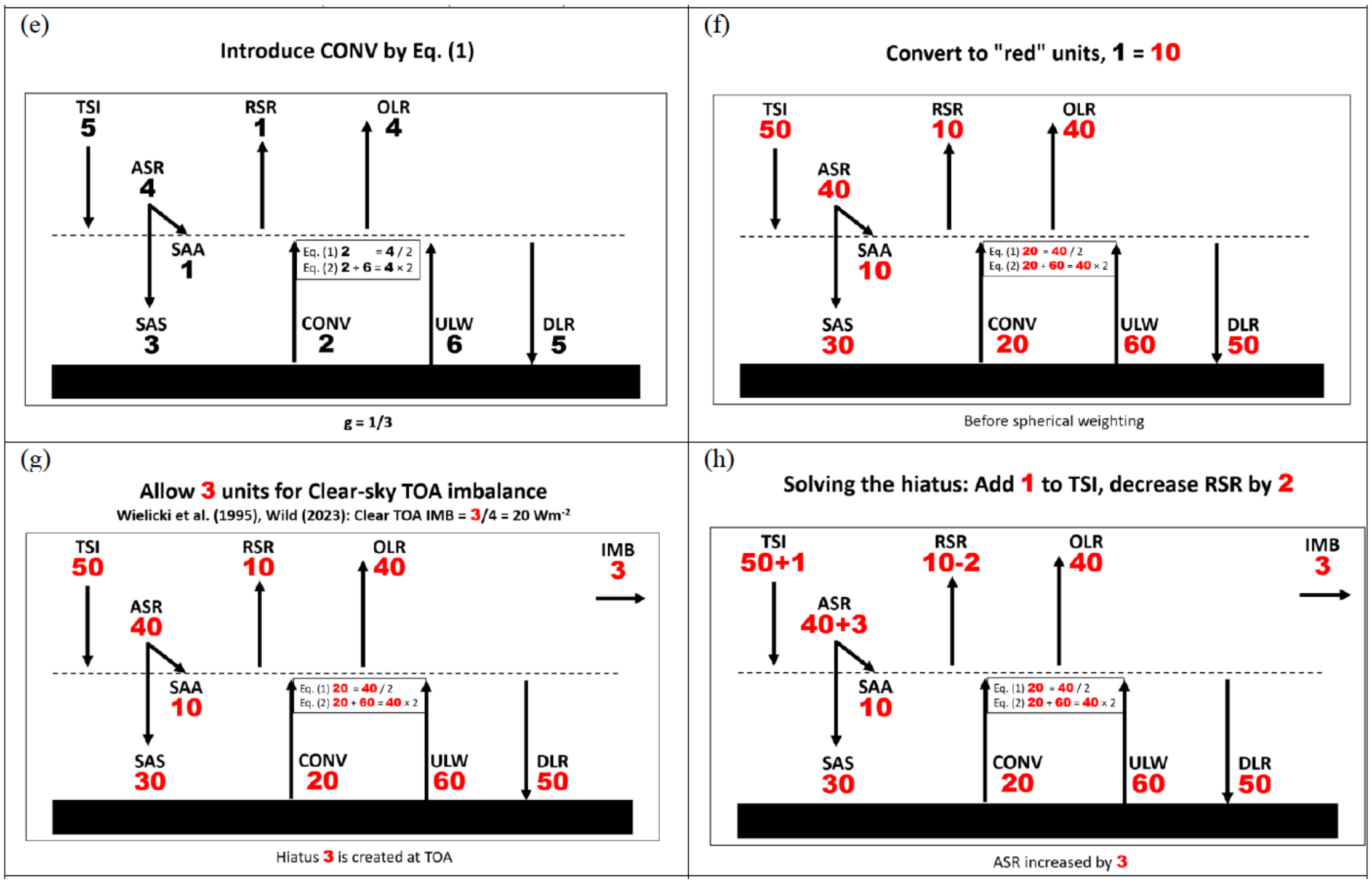

***Figure 11 (e-h)*** *(page 10) Upper row, left panel (e) Introduce convection at the surface by Eq. (1) as 2 units, therefore upward longwave (ULW) will be 6 units. Hence the normalized clear-sky greenhouse factor $g = 1/3$ was established. No other change was made. Upper row, right panel (f) Convert into “red” units, by 1 “black” unit = 10 “red” units. Note that these flux components are assumed on the intercepting cross-section disk to incoming solar radiation (that is, before division by 4 for spherical weighting). Lower row, left panel (g) Now let us utilize our previous recognition that IPCC AR6 (2021) (Wild et al. 2018, Wild 2020) report an imbalance at the TOA in clear-sky, being equal to 3/4 units after spherical weighting, that is, 3 units on the cross-section disk. Introducing that, a hiatus of 3 units was created at TOA. Lower row right panel (h) Hiatus is solved by increasing TSI by 1 unit and decreasing RSR by 2 units, absorbed solar radiation therefore is increased by 3 units.*

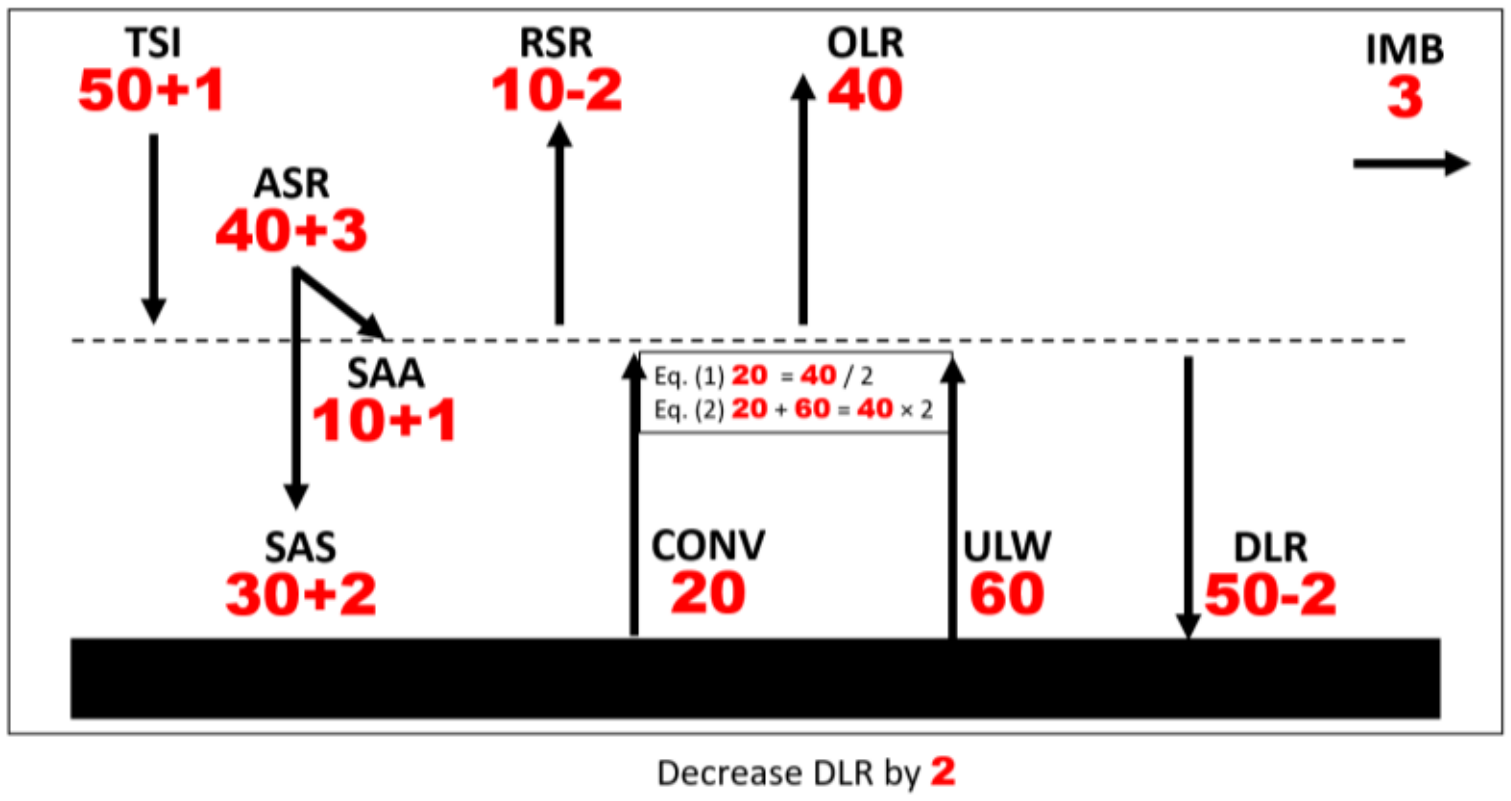

***Figure 12*** *The final step: Re-distribute the surplus of 3 units in ASR, by keeping the atmosphere/surface ratio as 1/2, by adding 1 unit to atmospheric absorption and 2 units to surface solar absorption; therefore, to keep the balance at the surface, decreasing DLR by 2 units. This completes the construction of the clear-sky system (units on the disk, before division by 4).*

Divide by 4 for spherical weighting and insert the values in $Wm^{-2}$ using Incoming Solar Radiation from the most recent CERES observations as 340.17 $Wm^{-2}$ as 51/4 units; then 1 unit will be 26.68 $Wm^{-2}$.

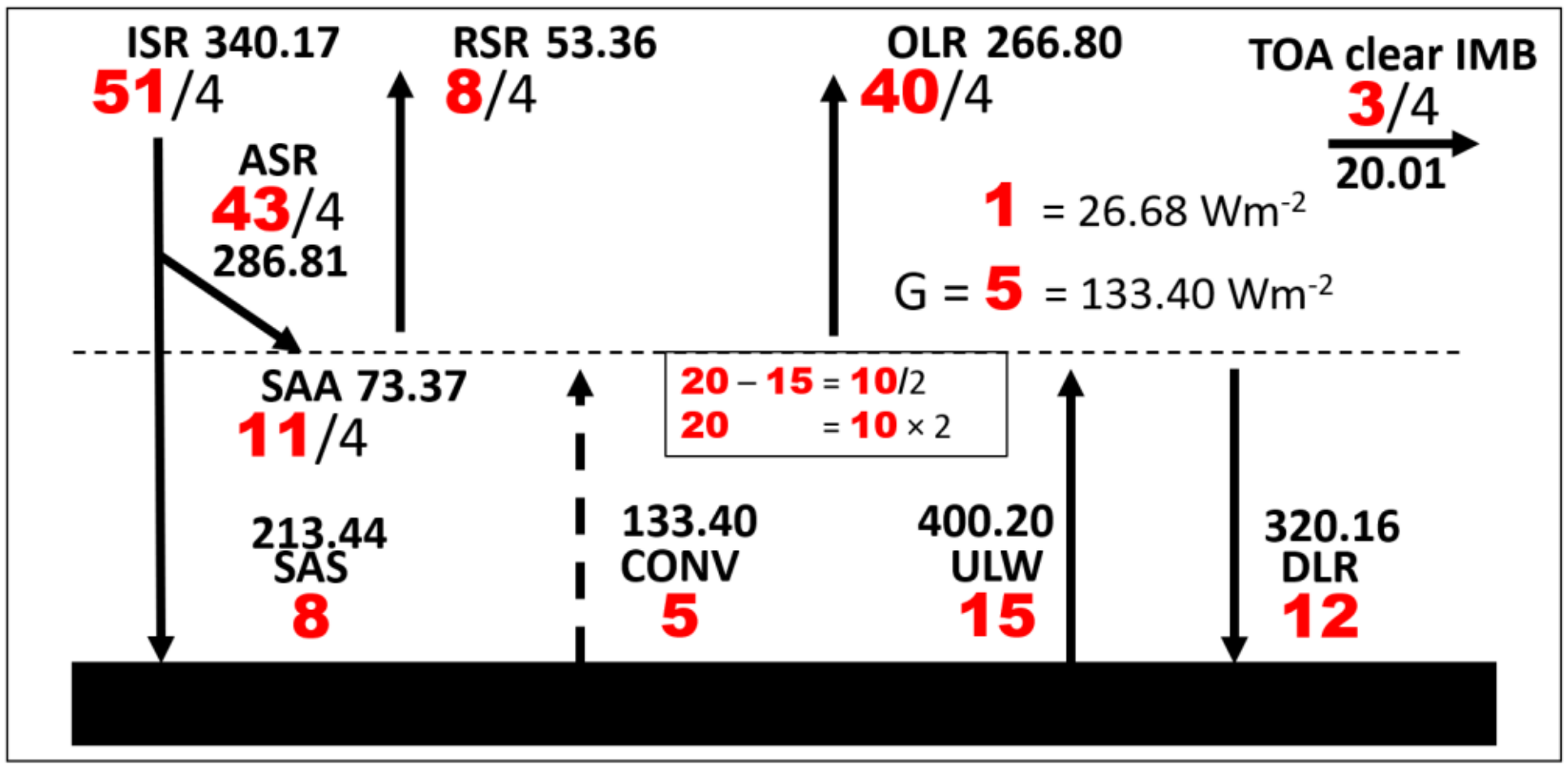

***Figure 13*** *The clear-sky system on the sphere.*

From here, the all-sky system can easily be created, by decreasing OLR to 36/4 units and, under equilibrium conditions (no imbalance at TOA), setting RSR to 15/4 units.

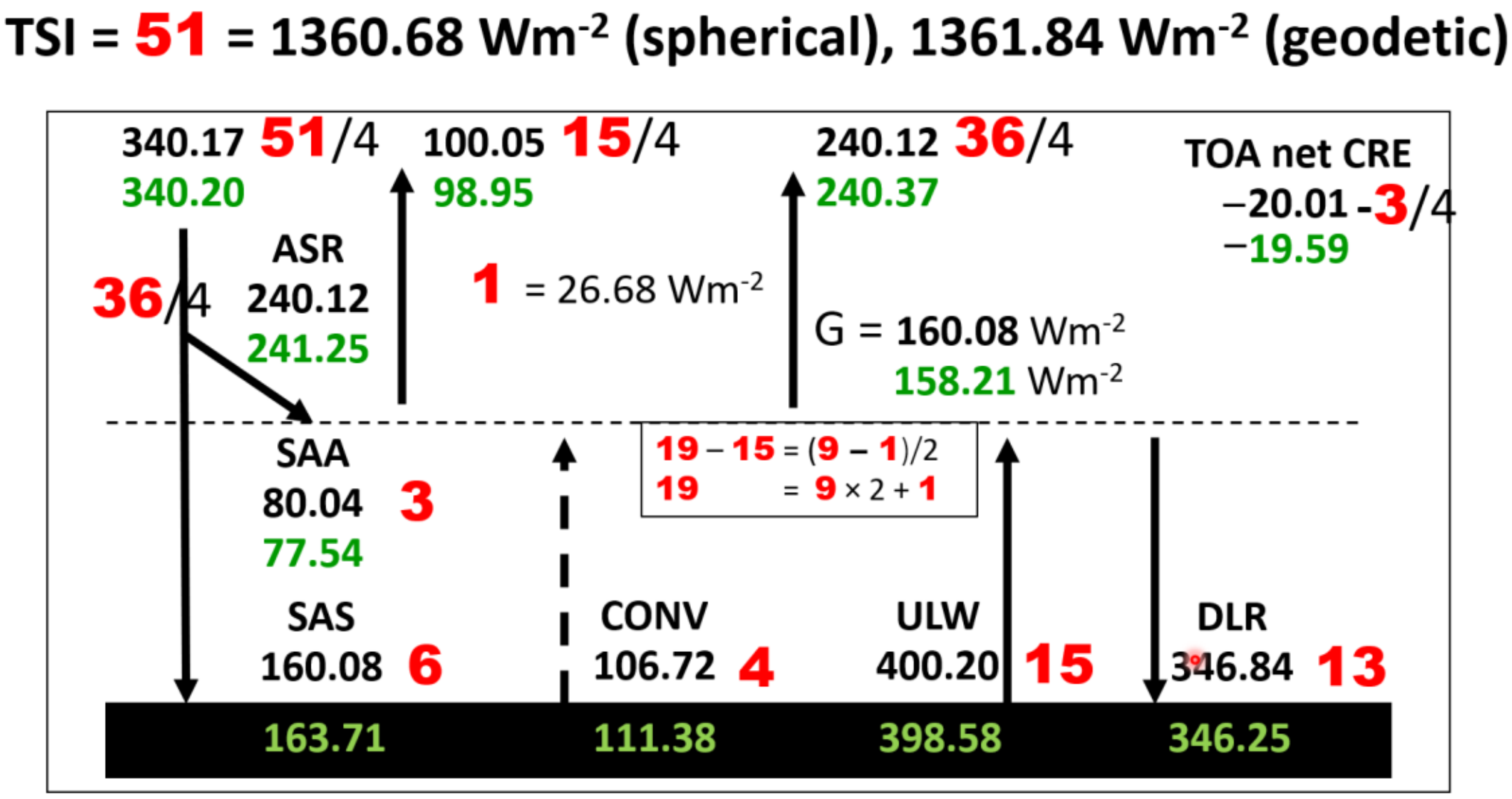

***Figure 14** The all-sky system on the sphere. “geodetic” refers to weighting with a factor of 4.0034. Theory in black, data from CERES EBAF Ed4.2 in green (there are slight differences between Ed4.2 here and Ed4.2.1 in Tables 5-6).*

## 5 Summary

Here, we have provided an integer solution to the four equations and extended the resulting structure to other annual global mean flux components not explicitly included in these equations. We have also presented a geometric construction of the complete system, encompassing shortwave and longwave radiative fluxes as well as nonradiative fluxes under both clear-sky and all-sky conditions, at the TOA, within the atmosphere, and at the surface, with total solar irradiance as the sole numerical input parameter.

**Corresponding author:** Miklos Zagoni, e-mail: mzagoni@staff.elte.hu

## Data Availability

CERES EBAF Ed4.2.1 data were downloaded from the NASA CERES website using the NASA Langley Research Center CERES ordering tool at https://ceres.larc.nasa.gov/data. The main results of this paper, together with the supporting observational evidence, were previously presented by the author in a series of contributed science presentations at NASA CERES Science Team Meetings between 2017 and 2026. The presentations are publicly available at https://ceres.larc.nasa.gov/science/presentations/.

## References

Hartmann D (1994) Global Physical Climatology. *Academic Press*.

IPCC AR5 (2013) Hartmann D, Klein Tank A, Rusticucci M et al. 2013: Observations: Atmosphere and Surface. In: Climate Change 2013: The Physical Science Basis. Contribution of Working Group I to the Fifth Assessment Report of the Intergovernmental Panel on Climate Change. Cambridge University Press, Cambridge, United Kingdom and New York, NY, USA.

IPCC AR6 (2021) Forster P, Storelvmo T, Armour K et al. 2021: The Earth’s Energy Budget, Climate Feedbacks, and Climate Sensitivity. In Climate Change 2021: The Physical Science Basis. Contribution of Working Group I to the Sixth Assessment Report of the Intergovernmental Panel on Climate Change. Cambridge University Press, Cambridge, United Kingdom and New York, NY, USA, pp. 923–1054, doi:10.1017/9781009157896.009.

Loeb N (2014) The Recent Pause in Global Warming: A Temporary Blip or Something More Permanent? *Langley Colloquium Series & Sigma Series Lecture*. NASA Langley Research Center, August 5, 2014

Stephens G, Li J, Wild M et al. (2012) An update on Earth’s energy balance in light of the latest global observations. *Nature Geoscience*, Nature Geoscience, 5, 691–696, https://doi.org/10.1038/ngeo1580.

Stephens GL and L’Ecuyer T (2015). The Earth's energy balance. *Atmospheric Research*, 166, 195–203. DOI: https://doi.org/10.1016/j.atmosres.2015.06.024

Stevens B. and Schwartz SE (2012). Observing and modeling Earth's energy flows. *Surveys in Geophysics*, 33, 779–816. https://doi.org/10.1007/s10712-012-9184-0

Stephens G, Polcher J, Zeng X, et al. (2023) The First 30 Years of GEWEX. *Bulletin of the American Meteorological Society*, https://doi.org/10.1175/BAMS-D-22-0061.1.

Wielicki B, Cess R, King M et al. (1995) Mission to planet Earth: Role of clouds and radiation in climate. *Bulletin of the American Meteorological Society*, Vol. 76, No. 11, 2125-2153.

Wild M, Folini D, Schär C. et al. (2013). The global energy balance from a surface perspective. *Climate Dynamics*, 40, 3107–3134. https://doi.org/10.1007/s00382-012-1569-8

Wild M, Hakuba M, Folini D, et al. (2018) The cloud-free global energy balance and inferred cloud radiative effects: an assessment based on direct observations and climate models. *Climate Dynamics*, https://doi.org/10.1007/s00382-018-4413-y

Wild M (2020) The global energy balance as represented in CMIP6 climate models. *Climate Dynamics* 55:553–577, https://doi.org/10.1007/s00382-020-05282-7

Zagoni M (2026) An implication of the Schwarzschild equation and its observational verification. https://doi.org/10.48550/arXiv.2612.19147